\ifdefined\pdfminorversion\pdfminorversion=7\relax\fi
\documentclass[10pt,twocolumn,letterpaper]{article}
\usepackage[T1]{fontenc}
\usepackage[pagenumbers]{cvpr}
\usepackage{microtype}
\usepackage{amsmath,amssymb,graphicx,booktabs,tabularx,array}
\usepackage{float,placeins}
\definecolor{cvprblue}{rgb}{0.21,0.49,0.74}
\usepackage[breaklinks,colorlinks,allcolors=cvprblue]{hyperref}

\hypersetup{pdfauthor={Yuxuan Wang, Qibiao Li, Youcheng Cai, Ligang Liu},pdftitle={VolGauss: Learning Compact Gaussian Representations for Interactive Volume Visualization}}
\title{VolGauss: Learning Compact Gaussian Representations\\for Interactive Volume Visualization}
\author{Yuxuan Wang\qquad Qibiao Li\qquad Youcheng Cai\qquad Ligang Liu\\University of Science and Technology of China}
\makeatletter
\patchcmd{\@maketitle}{\vspace*{24pt}}{\vspace*{8pt}}{}{}
\makeatother
\begin{document}
\maketitle
\suppressfloats[t]
\begin{abstract}
Interactive volume visualization requires a representation that renders efficiently during camera navigation and adapts rapidly to transfer-function (TF) edits. Existing Gaussian approaches either fit each volume separately, require reference images, or derive their output allocation from a prediction grid. We present VolGauss, a feed-forward framework that converts a scalar volume and TF directly into a prescribed number of 3D Gaussians without per-volume optimization. Spatially Anchored Query Aggregation gathers local field and TF evidence into a fixed set of queries and predicts Gaussian centers within spatial blocks. Field-Guided Relational Refinement reads the original field near these centers and exchanges information among neighboring proposals to refine the representation. Explicit TF evaluation determines color and opacity over the resulting Gaussian supports. The generated representation is reused for camera navigation and regenerated after a TF edit. With 8,192 Gaussians, VolGauss achieves 33.51 dB PSNR on 20 scientific test volumes and 34.61 dB on 20 medical test volumes. Matched warm-start ablations support the contributions of local field reading and neighbor interaction. Single-case measurements show approximately 52 ms generation-plus-rendering latency, while a fixed-checkpoint TF interpolation demonstrates appearance and visibility changes without per-TF fitting. The code will be made publicly available upon acceptance.
\end{abstract}
\begin{figure}[t]
\centering
\includegraphics[width=\columnwidth]{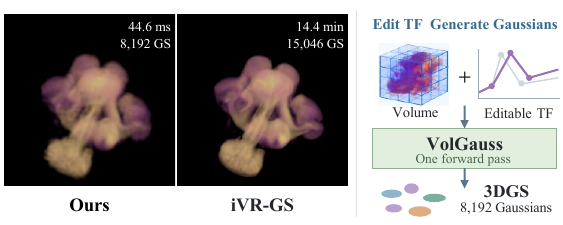}
\caption{VolGauss generates 8,192 Gaussians from a scalar volume and an editable transfer function in one forward pass.}
\label{fig:teaser}
\end{figure}
\section{Introduction}
\label{sec:introduction}
Interactive volume visualization supports applications ranging from anatomical exploration in medical education~\cite{niedermayr2024cinematic} to the analysis of large-scale computational fluid dynamics simulations~\cite{faltynkova2025workflow}. Users explore these three-dimensional fields by changing the camera view and adjusting a transfer function (TF), which maps scalar values to color and opacity to reveal structures of interest~\cite{ljung2016transfer}. Effective exploration requires responsive visual feedback during both camera navigation and TF editing. Nevertheless, direct volume rendering (DVR) repeatedly samples and integrates the field along viewing rays, making high-quality feedback increasingly costly as volume resolution and visual complexity grow. This motivates representations that support efficient rendering and rapid adaptation to changes in visibility.

3D Gaussian Splatting (3DGS) offers an explicit representation through anisotropic primitives that can be rasterized efficiently~\cite{kerbl2023gaussian}. Recent methods adapt Gaussian proxies to volume visualization and provide different forms of appearance control~\cite{tang2025ivr,dyken2025veg,gao2026factor}. Nevertheless, these methods rely on time-consuming per-volume iterative optimization to estimate Gaussian parameters. Feed-forward approaches instead learn to generate volumetric Gaussian representations without per-volume fitting. VVGT~\cite{wang2026vvgt} uses a dual-transformer network to combine calibrated multi-view appearance with initialized volumetric Gaussians for feed-forward attribute prediction. Render-FM~\cite{gao2026renderfm} adopts per-voxel Gaussian prediction, generating candidates on a prediction grid and instantiating a foreground subset. Such grid-based allocation can introduce redundant Gaussians in densely sampled regions and couple the primitive count to grid resolution, increasing memory consumption and rendering workload. Interactive visualization therefore requires fast generation and a compact representation that renders efficiently as views change.

These limitations motivate learning compact Gaussian representations that reflect volumetric structure rather than voxel sampling density. Inspired by the query-based Gaussian representations in C3G~\cite{an2025c3g} and TokenGS~\cite{ren2026tokengs}, we aggregate relevant field evidence into learnable queries, allowing Gaussian locations and attributes to be inferred without assigning an output primitive to every voxel. However, extending this idea to interactive volume visualization presents two challenges. First, \textit{preserving spatial detail within a compact representation} requires queries to capture thin structures and sharp transitions that compressed local features may obscure. Predictions in neighboring regions must also be coordinated to avoid redundant overlap or gaps in coverage. Second, \textit{rapidly adapting the representation to TF-dependent visibility} requires more than updating color and opacity: a TF edit may reveal previously transparent structures, changing which regions need to be represented. Gaussian geometry and appearance must therefore adapt to the requested TF without costly iterative fitting that would delay interaction.

To address these challenges, we propose \textbf{VolGauss}, a feed-forward framework that learns to generate compact Gaussian representations for interactive volume visualization. Given a scalar volume and a TF, VolGauss predicts a prescribed number of Gaussian slots independent of voxel resolution, without per-volume optimization. First, \textbf{Spatially Anchored Query Aggregation (SAQA)} aggregates local volume and TF evidence into a fixed number of queries per spatial block, predicting coarse Gaussian centers according to the field structure and requested visibility. Then, \textbf{Field-Guided Relational Refinement (FGRR)} reads the original field around these centers to recover spatial detail and exchanges information across neighboring blocks to coordinate Gaussian placement and support. Explicit TF evaluation over the refined Gaussian supports determines color and opacity. For a fixed TF, the generated representation is reused for efficient rendering during camera navigation. After a TF edit, the feed-forward network rapidly regenerates the representation to reflect the updated visibility, supporting interactive exploration of different volumetric structures. Experiments on scientific test volumes demonstrate that VolGauss reconstructs volumetric appearance with a compact representation and a fixed Gaussian budget while enabling fast camera rendering and rapid regeneration after TF edits. 
Our contributions are threefold:
\begin{itemize}
    \item We introduce \textbf{VolGauss}, a TF-conditioned feed-forward framework that learns compact Gaussian representations for interactive volume visualization, supporting camera navigation through representation reuse and rapid regeneration after TF edits.
    \item We propose \textbf{Spatially Anchored Query Aggregation}, which aggregates local volume and TF evidence into fixed output slots with learned, block-constrained centers.
    \item We develop \textbf{Field-Guided Relational Refinement}, combining direct local field reading, cross-block proposal coordination, and explicit TF-guided appearance assembly.
\end{itemize}

\section{Related Work}
\noindent\textbf{Volume rendering and editable representations.} Direct volume rendering classifies and composites scalar samples along rays~\cite{levoy1988display,drebin1988volume,Max1995Optical}. Pre-integration and GPU acceleration reduce this workload~\cite{engel2001preintegrated,kruger2003acceleration,beyer2015state}. TF design uses boundary cues and multidimensional classification~\cite{Kindlmann1998SemiAutomatic,Kniss2002Multidimensional}, visibility criteria~\cite{Correa2009Visibility}, and differentiable optimization~\cite{Weiss2022DiffDVR,Pan2024DesignGalleries,ljung2016transfer}. Neural volume representations compress scalar fields for rendering~\cite{weiss2022fast,wu2024hash}; related radiance-field methods use implicit networks or explicit grids~\cite{mildenhall2020nerf,muller2022instant,fridovich2022plenoxels,chen2022tensorf}. Preserving scalar information permits reclassification after a TF edit, while appearance-specific proxies must also represent structures that become newly visible. We target reusable volume- and TF-conditioned primitives for volume rendering.

\noindent\textbf{Feed-forward Gaussian prediction.} Splatter Image predicts Gaussians from a single image~\cite{szymanowicz24splatter}; pixelSplat, MVSplat, TranSplat, and DepthSplat use sparse views~\cite{charatan2024pixelsplat,chen2024mvsplat,zhang2025transplat,xu2024depthsplat}, while SelfSplat studies pose-free prediction~\cite{Kang_2025_CVPR}. VolSplat uses voxel-aligned prediction~\cite{wang2025volsplat}. Image-conditioned methods infer geometry and appearance from observations; VolGauss receives the scalar field and TF directly. Compact token decoders organize outputs differently: C3G aggregates image features into Gaussian queries~\cite{an2025c3g}, and TokenGS decodes groups of Gaussians from output tokens~\cite{ren2026tokengs}. We draw on this separation of input features and output primitives, using known volume coordinates, local field evidence, TF conditioning, and cross-block refinement. In VolGauss, the total slot count is fixed by the queries rather than the number of input voxels. Spatial anchoring constrains Gaussian placement without redistributing slots between blocks.

\noindent\textbf{Gaussian representations for volume rendering.} iVR-GS composes editable models associated with basic TFs, while VEG encodes scalar values for TF-independent appearance mapping~\cite{tang2025ivr,dyken2025veg}. FactorSplat adds factorized appearance control to per-scene Gaussian proxies~\cite{gao2026factor}. VVGT~\cite{wang2026vvgt} predicts volumetric Gaussian attributes from initialized primitives and calibrated multi-view images. We instead condition generation directly on a scalar volume and TF, avoiding reference-image inputs at inference. Our adapted VVGT comparison therefore represents a distinct input setting. Render-FM~\cite{gao2026renderfm} is a related volume-input feed-forward approach: it predicts candidate 6D Gaussians on a half-resolution grid and selects a foreground subset. VolGauss prescribes the number of output 3D Gaussian slots and predicts their centers from local volume and TF evidence. These are architectural distinctions; they do not establish a quality or efficiency advantage over a matched-budget grid decoder. Gaussian radiance caching for volume path tracing~\cite{bauer2025gscache} addresses a complementary rendering problem.

\section{Preliminaries}
\noindent\textbf{Direct volume rendering.} Transfer function (TF) map scalar values $s$ to RGB colors $c(s)$ and opacity $\alpha(s)$.
ParaView provides separate controls for the colormap and opacity mapping.
Direct volume rendering composites these samples along each viewing ray~\cite{Max1995Optical}:
\begin{equation}
    I = \sum_{j=1}^{N} T_j a_j c_j + T_{N+1}c_{\mathrm{bg}},
\label{eq:volume_compositing}
\end{equation}
where $a_j$ is opacity corrected for the sample distance, $c_j$ is color after shading, $T_j=\prod_{i<j}(1-a_i)$ is transmittance, and $c_{\mathrm{bg}}$ is the background color.

\noindent\textbf{Gaussian splatting.} We represent a volume by a set of anisotropic 3D Gaussians $\mathcal G=\{\mathbf g_i\}_{i=1}^{N}$, where $\mathbf g_i=(\boldsymbol\mu_i,\boldsymbol\Sigma_i,\mathbf c_i,o_i)$ contains the center, covariance, color, and opacity of each primitive. The covariance is parameterized by positive axis scales and a rotation. Given a camera $\pi$, the rasterizer projects these primitives onto the image plane and composites them in front-to-back depth order~\cite{kerbl2023gaussian}:
\begin{equation}
 \widehat I_{\pi}(\mathbf p)
 =\sum_{i=1}^{N}\mathbf c_i\alpha_i^{\pi}(\mathbf p)
 \prod_{j=1}^{i-1}\left(1-\alpha_j^{\pi}(\mathbf p)\right).
 \label{eq:gaussian_compositing}
\end{equation}
Here $\alpha_i^{\pi}(\mathbf p)$ is the opacity-weighted response of the projected Gaussian at pixel $\mathbf p$, and the indices follow the depth order for $\pi$. Once generated, $\mathcal G$ supports camera navigation without repeated volume-to-Gaussian conversion.

\begin{figure*}[t]
\centering
\includegraphics[width=\textwidth]{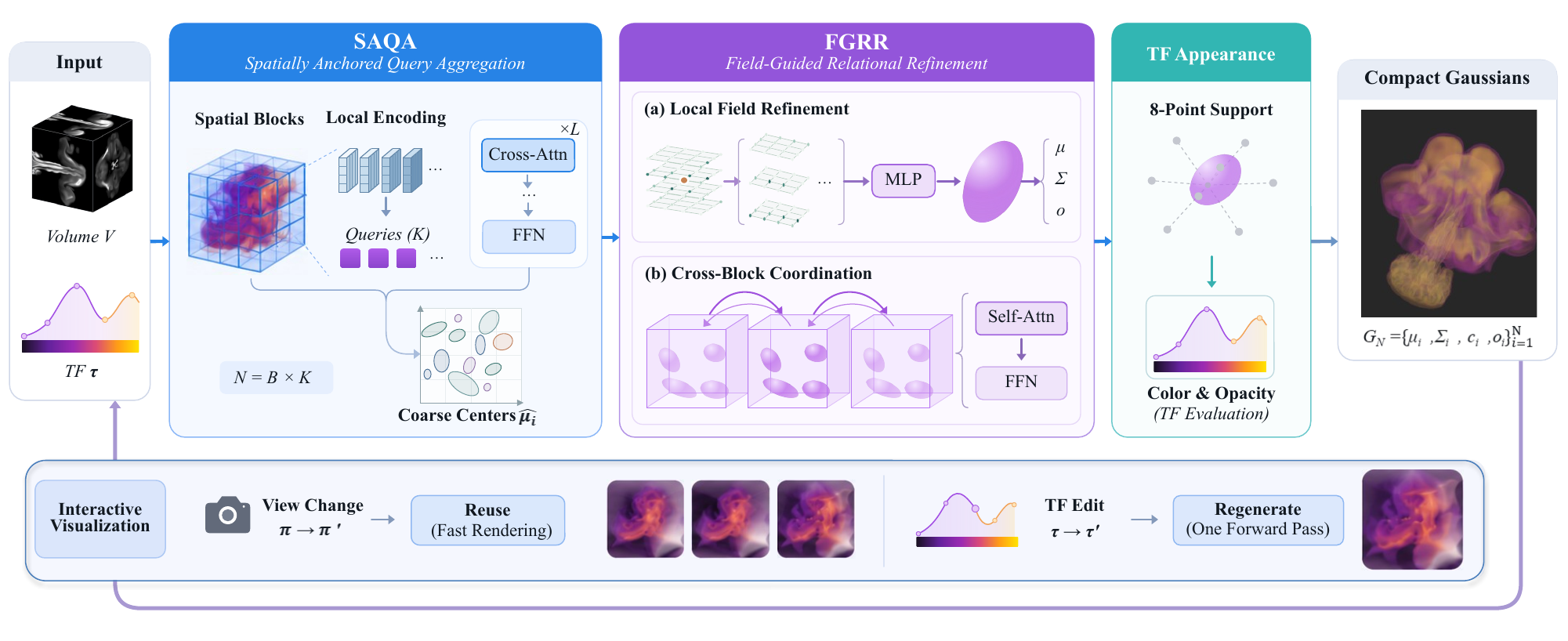}
\caption{\textbf{VolGauss overview.}
(a) \textbf{SAQA} aggregates volume and TF evidence into fixed queries and predicts coarse Gaussian centers.
(b) \textbf{FGRR} rereads the local field and coordinates adjacent proposals to refine Gaussian placement and support.
(c) \textbf{TF-guided assembly} evaluates eight support samples to determine color and opacity for the refined Gaussians.}
\label{fig:pipeline}
\end{figure*}

\section{Method}
\label{sec:method}
We introduce \textbf{VolGauss}, a feed-forward framework that converts a scalar volume $V$ and a transfer function (TF) $\tau$ into a prescribed number of Gaussian slots $N$ for interactive volume visualization (Fig.~\ref{fig:pipeline}). The framework consists of two learned modules. \textbf{Spatially Anchored Query Aggregation (SAQA)} aggregates local volume and TF evidence into a compact set of queries and predicts coarse Gaussian centers (Sec.~\ref{sec:saqa}). \textbf{Field-Guided Relational Refinement (FGRR)} recovers local field detail and coordinates neighboring proposals (Sec.~\ref{sec:fgrr}). Explicit TF-guided appearance assembly then determines color and opacity over the refined supports (Sec.~\ref{sec:assembly}). Camera navigation reuses the representation; each TF edit triggers one-pass regeneration.

\noindent\textbf{Problem formulation.} \label{sec:formulation}
Let $V$ be a scalar volume with known voxel spacing and physical extent, and let $\tau$ map scalar values to color and opacity. Given a configured output budget $N$, VolGauss predicts
\begin{equation}
\mathcal G_N=F_N(V,\tau),
\qquad
\widehat I_\pi=\mathcal R(\mathcal G_N,\pi).
\label{eq:formulation}
\end{equation}
Here $F_N$ comprises SAQA and FGRR followed by deterministic appearance assembly, while $\mathcal R$ renders the Gaussians from a camera $\pi$. The output is $\mathcal G_N=\{\mathbf g_i\}_{i=1}^{N}$, where $\mathbf g_i=(\boldsymbol\mu_i,\boldsymbol\Sigma_i,\mathbf c_i,o_i)$ contains a center, covariance, color, and opacity. Slots with zero opacity still count toward $N$. The input voxel count does not determine $N$, although it affects input processing. Different budgets require separately trained configurations. No reference images or per-volume parameter fitting are required for a test volume. The formulation also applies to medical volumes; label-assisted visualization remains a separate setting.

\subsection{Spatially Anchored Query Aggregation}
\label{sec:saqa}
Grid-based Gaussian prediction couples primitive allocation to sampling resolution, which can introduce redundant Gaussians and increase memory consumption and rendering workload. We therefore seek a compact representation with a prescribed primitive count and locations that follow volumetric structure and TF-dependent visibility. To this end, we introduce \textbf{Spatially Anchored Query Aggregation (SAQA)}, which gathers local volume and TF evidence into a fixed set of spatially anchored learnable queries. Predicting Gaussian centers from these queries separates the output count from voxel resolution while allowing placement to respond to the requested visibility.

\noindent\textbf{Query aggregation.} We partition the physical domain $\Omega$ into $B$ spatial blocks $\{\Omega_b\}_{b=1}^{B}$ and assign $K$ learnable queries to each block. This allocation fixes the output count to $N=BK$, while each query predicts a location within its assigned block. Within block $b$, a local 3D encoder $E$ embeds the scalar field and its TF responses into a token memory $\mathbf T_b$. The query templates are conditioned on the requested TF and physical scale, yielding $\mathbf Q_b$. We aggregate the local evidence through $L$ attention stages:
\begin{equation}
\begin{aligned}
\mathbf T_b&=E(V|_{\Omega_b},\tau),\\
\overline{\mathbf Q}_b&=\operatorname{Block}^{L}
\left(\mathbf Q_b;\mathbf T_b\right).
\end{aligned}
\label{eq:saqa}
\end{equation}
Here $\mathbf Q_b\in\mathbb R^{K\times d}$ and $\mathbf T_b\in\mathbb R^{M\times d}$ contain $K$ queries and $M$ memory tokens of width $d$, respectively. Each stage applies cross-attention with $\mathbf T_b$ as both keys and values, followed by query self-attention and a feed-forward layer. Each row of $\overline{\mathbf Q}_b$ defines an aggregated query $\mathbf q_i$, from which a center head predicts $\boldsymbol\mu_i=H_\mu(\mathbf q_i)$ constrained to $\Omega_b$. The module outputs the coarse slots $\mathcal Q_{\mathrm A}=\{(\mathbf q_i,\boldsymbol\mu_i)\}_{i=1}^{N}$ for subsequent field-guided refinement. The base configuration uses $B=8^3=512$, $K=16$, $M=64$, and $L=3$, producing 8,192 slots.

\noindent\textbf{Refinement preparation.} The coarse centers provide spatial anchors for subsequent refinement. We parameterize each proposal by a center and attributes $\mathbf a_i=(\mathbf s_i,\mathbf r_i,\rho_i,\eta_i)$, comprising axis scales, rotation, a density factor, and an existence factor. The scales and rotation determine the covariance $\boldsymbol\Sigma_i$. Shared token heads decode these quantities after the query updates in FGRR, with centers constrained to their assigned blocks. To prepare the local evidence used by FGRR, we sample the original volume and its TF responses around each coarse center:
\begin{equation}
\mathbf S_i=\operatorname{Sample}(V,\tau;\boldsymbol\mu_i),
\qquad \mathbf L_i=E(\mathbf S_i).
\label{eq:local_evidence}
\end{equation}
The sampler uses a $4^3$ stencil scaled by voxel spacing and block extent. The encoded samples $\mathbf L_i$ form a local key-value memory for the corresponding query, providing direct access to field detail that the block features may obscure. The memories and coarse slots then feed refinement.

\subsection{Field-Guided Relational Refinement}
\label{sec:fgrr}
Compact block features can obscure thin structures and sharp transitions, while independently predicted proposals may overlap redundantly or leave gaps across block boundaries. TF edits further require Gaussian supports to follow changes in visibility, including structures that were previously transparent. To address these requirements, we introduce \textbf{Field-Guided Relational Refinement (FGRR)}, which recovers local field detail and coordinates neighboring proposals before explicit TF-guided appearance assembly. These operations preserve the fixed output count established by SAQA.

\noindent\textbf{Proposal refinement.} For each slot $i$, the SAQA query $\mathbf q_i$ first attends to the local memory $\mathbf L_i$ prepared in Eq.~\ref{eq:local_evidence}. This operation incorporates evidence from the original field and the requested TF into the compact token:
\begin{equation}
\widetilde{\mathbf q}_i=\operatorname{Attn}\!\left(\mathbf q_i;\mathbf L_i\right).
\label{eq:fgrr_local}
\end{equation}
The shared heads decode an updated center $\widetilde{\boldsymbol\mu}_i=H_\mu(\widetilde{\mathbf q}_i)$ and attributes $\widetilde{\mathbf a}_i$, providing the current geometry and density-related state. We then connect proposals in adjacent blocks and exchange geometry-aware messages to coordinate their placement and support. Let $\mathcal N_i$ contain neighboring slots at finite spatial offsets. Using token features and decoded states, we apply relational refinement:
\begin{equation}
\widehat{\mathbf q}_i
=\operatorname{Graph}\!\left(
\widetilde{\mathbf q}_i,
\{\widetilde{\mathbf q}_j\}_{j\in\mathcal N_i}
\right).
\label{eq:fgrr_graph}
\end{equation}
We apply two rounds of message exchange, with bounded center residuals that keep each proposal inside its assigned block. The graph operates on the locally conditioned states without additional field sampling. The same heads decode the final geometry and density/existence factors from $\widehat{\mathbf q}_i$.

\section{TF-Guided Appearance Assembly}
\label{sec:assembly}
Given the refined geometry, we determine appearance by evaluating the requested TF over each Gaussian support. We sample the original volume at eight fixed offsets around $\boldsymbol\mu_i$, scaled by the largest predicted axis scale. Denoting the TF opacity and color at sample $j$ by $\alpha_{i,j}$ and $\mathbf C_{i,j}$, respectively, we compute an opacity-weighted color and a mean extinction descriptor:
\begin{equation}
\begin{aligned}
\mathbf c_i&=\frac{\sum_{j=1}^{8}\alpha_{i,j}\mathbf C_{i,j}}
{\max(\sum_{j=1}^{8}\alpha_{i,j},\epsilon)},\\
\overline e_i&=-\frac{1}{8}\sum_{j=1}^{8}
\log\!\left(1-\min(\alpha_{i,j},1-\epsilon)\right).
\end{aligned}
\label{eq:assembly}
\end{equation}
Here $\epsilon=10^{-6}$ ensures numerical stability. The opacity $o_i$ combines $\overline e_i$ with the decoded density factor and a support length derived from $\mathbf s_i$, gated by the existence factor $\eta_i$. This assembly approximates volumetric extinction and completes $\mathbf g_i=(\boldsymbol\mu_i,\boldsymbol\Sigma_i,\mathbf c_i,o_i)$ without an additional learned decoder. For a fixed volume and TF, the resulting $\mathcal G_N$ is reused during camera navigation. A TF edit reruns the full conversion, including TF preparation, both learned modules, and appearance assembly, adapting geometry and appearance while the output count remains $N$. Rendering cost depends on projected extent, overlap, and resolution.

\section{Training Objective}
\label{sec:training}
We train both modules jointly across volumes and TFs using rendering supervision. The objective combines weighted RGB L1, structural similarity, alpha L1, and a Sobel-gradient term:
\begin{equation}
 \mathcal L=\mathcal L_{\mathrm{RGB}}+
 \lambda_s(1-\mathrm{SSIM})+\lambda_a\mathcal L_{\alpha}
 +\lambda_g\mathcal L_{\mathrm{grad}}.
\end{equation}
The coefficients $(\lambda_s,\lambda_a,\lambda_g)$ are set to $(0.2,1,0.5)$. Parameters are shared across volumes and TFs.

\section{Experiments}
\raggedbottom
We evaluate VolGauss on scientific scalar fields and medical CT volumes. The benchmarks and their evaluation rules are introduced first, followed by the model and baseline setup, numerical comparisons, and interaction cost. Ablations of the two learned stages are reported separately in Sec.~\ref{sec:ablation}.

\subsection{Benchmarks}
\noindent\textbf{Scientific volumes.} Our scientific data are collected from The Well~\cite{thewellData}, yt~\cite{ytSampleData}, the Johns Hopkins Turbulence Database~\cite{jhtdbData}, and Open SciVis. We use 407 volumes for training and 189 for validation. Baseline comparisons are evaluated on 20 test volumes excluded from training. Each test volume uses two TF conditions and four held-out cameras, yielding 160 evaluation images.

\noindent\textbf{Medical CT volumes.} Our medical data are drawn from TotalSegmentator v2.0.1~\cite{totalseg201data}, with 891 training, 145 validation, and 89 test cases. We evaluate baseline comparisons on 20 test volumes selected by a fixed patient-ID hash and anatomy-stratified rule before inspecting predictions. Each test volume uses two TF conditions and four held-out cameras, yielding 160 evaluation images. VolGauss takes CT intensity and the TF as input, without segmentation.

\begin{table*}[!t]
\centering
\small
\setlength{\tabcolsep}{2.5pt}
\caption{Cross-domain comparison. Bold, underlining, and italic denote the first, second, and third values within each domain.}
\label{tab:crossdomain_combined}
\begin{tabular*}{\textwidth}{@{\extracolsep{\fill}}p{0.58in}p{0.86in}>{\raggedright\arraybackslash}p{1.28in}rrrrr@{}}
\toprule
Domain & Method & Input & PSNR$\uparrow$ & SSIM$\uparrow$ & LPIPS$\downarrow$ & Time $\downarrow$ & Gaussians \\
\midrule
Scientific & VolGauss & Volume + TF & \textit{33.514} & \textit{0.9337} & \underline{0.1422} & \textbf{50.25 ms} & 8,192 \\
& VVGT$^\dagger$ & 12 views + cameras & 21.314 & 0.8366 & 0.2406 & \underline{1.16 s} & 48,792 \\
& Densified 3DGS & Volume + 16 views & \textbf{40.336} & \textbf{0.9691} & \textbf{0.1000} & \textit{34.12 s} & 10,414 \\
& iVR-GS & 16 views & \underline{37.323} & \underline{0.9454} & \textit{0.1456} & 14.61 min & 193,887 \\
\midrule
Medical & VolGauss & CT + TF & \underline{34.612} & \underline{0.9354} & \underline{0.2206} & \textbf{14.67 ms} & 8,192 \\
& VVGT$^\dagger$ & 12 aligned views & 25.775 & 0.8243 & 0.2811 & \underline{1.35 s} & 50,000 \\
& Densified 3DGS & CT + 16 views & \textbf{36.600} & \textbf{0.9655} & \textbf{0.1447} & \textit{22.50 s} & 13,434 \\
& iVR-GS & 16 views & \textit{31.002} & \textit{0.8990} & \textit{0.2467} & 637.0 s & 191,475 \\
\bottomrule
\end{tabular*}

\vspace{2pt}
\parbox{\textwidth}{\footnotesize $^\dagger$Adapted/aligned VVGT retrains; conditioning-view generation is excluded from the reported time.}
\end{table*}

\begin{figure*}[!t]
\centering
\includegraphics[width=\textwidth]{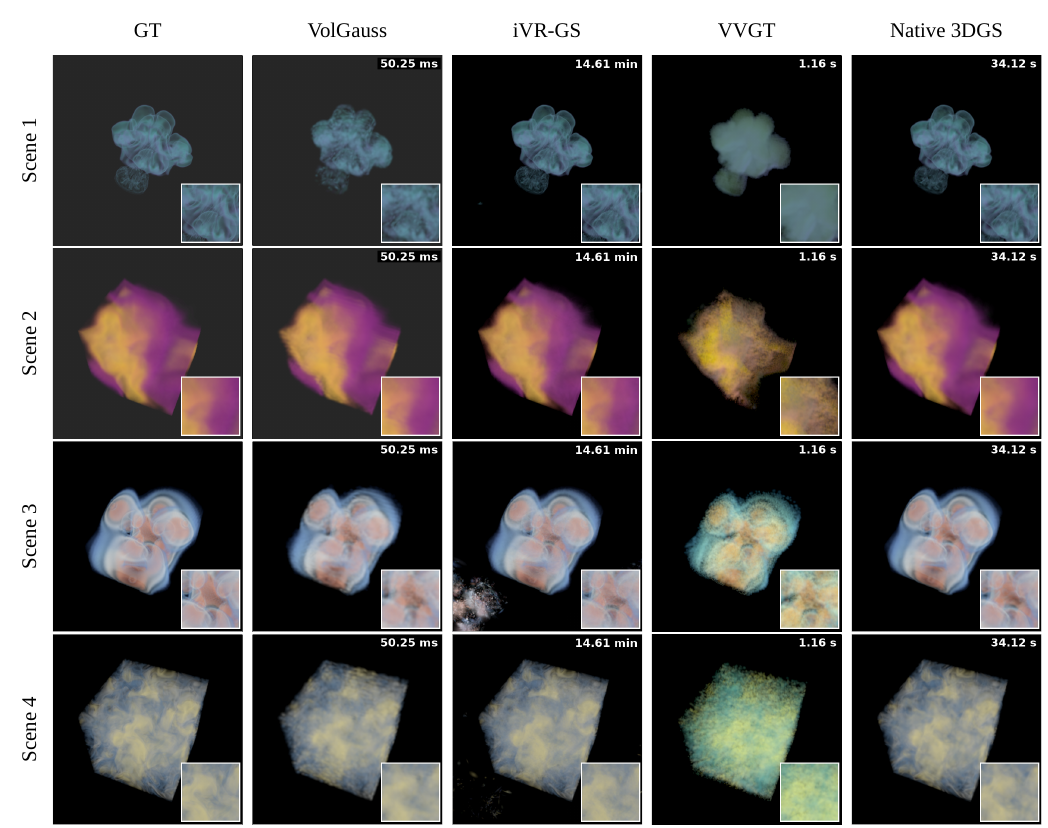}
\caption{Scientific comparisons at matched volumes, TFs, and cameras. Insets show local detail; times follow Table~\ref{tab:crossdomain_combined}.}
\label{fig:science_crossdomain_examples}
\end{figure*}
\begin{figure*}[!t]
\centering
\includegraphics[width=\textwidth]{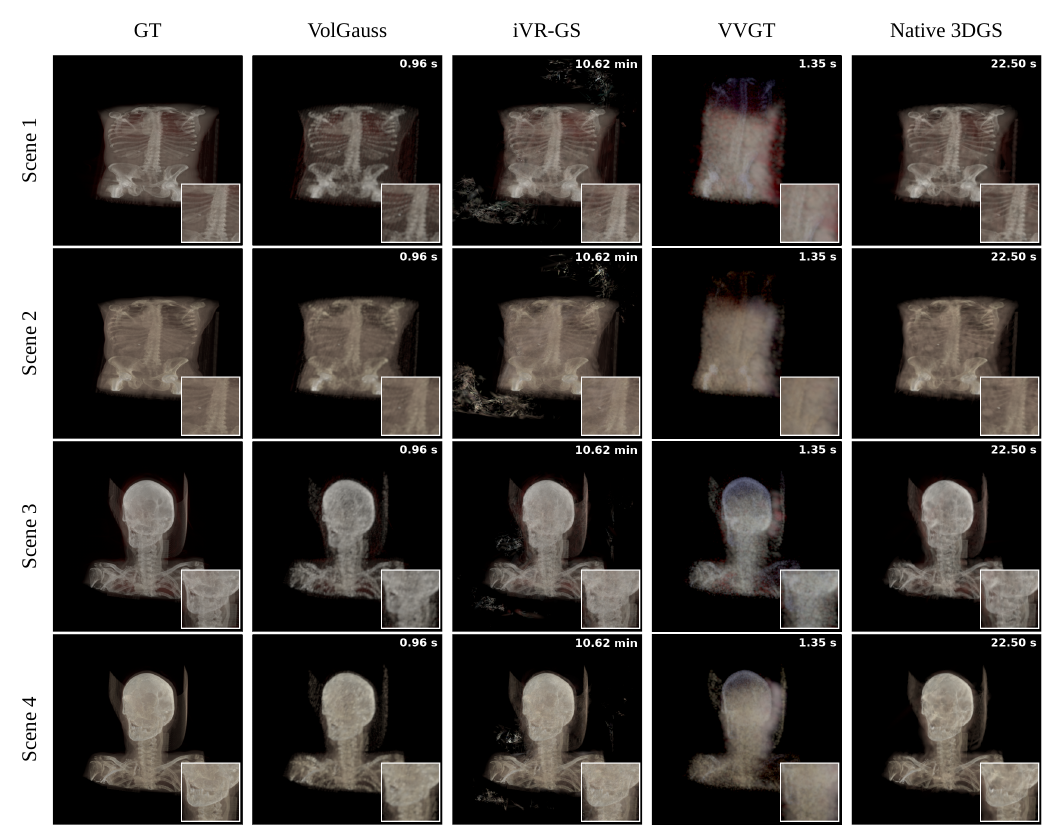}
\caption{Medical comparisons at matched cases, TFs, and cameras. VolGauss renderings use 131,072 Gaussians; Table~\ref{tab:crossdomain_combined} reports the 8,192-Gaussian model.}
\label{fig:medical_examples}
\end{figure*}

\begin{table*}[!t]
\centering
\small
\setlength{\tabcolsep}{4pt}
\caption{Output-budget diagnostic after 10,000 training steps. Generation time is measured on one RTX 4090D case.}
\label{tab:budget_diagnostic_main}
\begin{tabular*}{\textwidth}{@{\extracolsep{\fill}}rrrrrrr@{}}
\toprule
Gaussians & PSNR$\uparrow$ & SSIM$\uparrow$ & LPIPS$\downarrow$ & Gen. ms$\downarrow$ & Scene MiB & Peak GiB \\
\midrule
4,096 & 17.848 & 0.7303 & 0.3675 & 21.55 & 0.219 & 1.32 \\
8,192 & 23.607 & 0.8448 & 0.2538 & 45.94 & 0.438 & 2.17 \\
16,384 & 22.186 & 0.8405 & 0.2481 & 130.23 & 0.875 & 4.09 \\
32,768 & 22.301 & 0.8400 & 0.2450 & 435.51 & 1.750 & 7.77 \\
\bottomrule
\end{tabular*}
\end{table*}

\subsection{Experimental Setup}
\noindent\textbf{Model configurations.} Both evaluations use $B=8^3=512$ spatial blocks and $K=16$ slots per block, yielding $N=8192$ Gaussian slots. Scientific validation selects step 399,360; TF continuation starts there and selects 40,000; medical training runs 44,000 updates and validates at 42,000.

\noindent\textbf{Baselines.} VVGT~\cite{wang2026vvgt} is evaluated with adapted retrained configurations for science and medical intensity. The medical model starts from the science checkpoint and is trained on 12 disjoint CT cases comprising 24 case--TF pairs and 12 aligned \texttt{Sv09}/\texttt{Sb01} views per pair, 288 intensity images in total. Both variants run at native 504-square output. VVGT consumes multi-view imagery rather than a volume plus TF, so it is reported as a separate information setting. Fixed 3DGS~\cite{kerbl2023gaussian} uses volume- or CT-supported positions and 16 fitting views per unit--TF pair. Densified 3DGS uses the same fitting inputs and allows the Gaussian count to grow. Official iVR-GS~\cite{tang2025ivr} uses its two-stage per-pair fit. All fitted baselines use 16 fitting cameras and four validation cameras, and all reported cameras are excluded from fitting. VolGauss performs no test-unit or test-TF optimization.

\noindent\textbf{Metrics.} The cross-domain comparison and component ablation use full-image linear-RGB PSNR as the primary metric, together with SSIM~\cite{wang2004image} and LPIPS~\cite{zhang2018unreasonable}. Scores are averaged within each volume or case before aggregation so that image counts do not become the sample count. We report scientific and medical results separately.

\subsection{Baseline Comparisons}
We compare quality, preparation cost, and matched views.
\subsubsection{Numerical comparison}
\noindent\textbf{Scientific volumes.} On the 20 scientific test volumes, VolGauss achieves 33.514 dB PSNR, 0.9337 SSIM, and 0.1422 LPIPS (Table~\ref{tab:crossdomain_combined}). The adapted VVGT retrain obtains 21.314 dB PSNR, while Densified 3DGS and iVR-GS obtain 40.336 and 37.323 dB, respectively. VolGauss generates Gaussians directly from the volume and TF without per-pair optimization. The fitted baselines achieve higher reconstruction quality through separate optimization for each volume--TF pair, while VVGT uses multi-view images as input. Table~\ref{tab:crossdomain_combined} quantifies the preparation cost: VolGauss generation takes 50.25 ms, compared with 34.12 s for densified fitting and 14.61 min for iVR-GS, under their respective input settings. We apply the same protocol to the medical evaluation.

\noindent\textbf{Medical CT volumes.} VolGauss reaches 34.612 dB PSNR, 0.9354 SSIM, and 0.2206 LPIPS with 8,192 Gaussians (Table~\ref{tab:crossdomain_combined}). The aligned VVGT retrain reaches 25.775 dB PSNR and 0.8243 SSIM, while Densified 3DGS reaches 36.600 dB and official iVR-GS reaches 31.002 dB. VolGauss produces these results without case-specific fitting. Both domains thus use the same output count in the numerical comparison, while the higher-capacity medical renderings illustrate the visual behavior of the 131k configuration. This exposes a quality--preparation trade-off: direct volume input supports immediate reuse, while fitted methods require separate optimization for each new volume--TF pair.

\subsubsection{Visual comparison}
\noindent\textbf{Scientific volumes.} VolGauss preserves the dominant outer surfaces and the visibility changes induced by each TF, but its thin internal structures remain smoother than the fitted baselines. iVR-GS and native 3DGS recover sharper local detail from per-pair optimization, while the adapted VVGT prediction is visibly lower-detail. These views illustrate the trade-off between rapid feed-forward conversion and finer reconstruction through per-pair fitting.

\noindent\textbf{Medical CT volumes.} The two TF conditions expose different dense structures at a fixed camera. VolGauss follows these visibility changes without case-specific fitting, with softer boundaries and local haze relative to the reference.

\subsection{Interaction Cost}
VolGauss separates TF editing from camera navigation: an edit regenerates the Gaussian representation, while camera motion reuses it. On the measured A100 case at $512^2$, generation takes 50.65 ms and rendering the generated Gaussians takes 1.24 ms (p50). Generation plus rendering takes 51.92 ms, corresponding to about 19 updates per second before TF preprocessing. This supports responsive TF updates on the measured case while avoiding repeated conversion during navigation.

\begin{figure}[!t]
  \centering
  \includegraphics[width=\columnwidth]{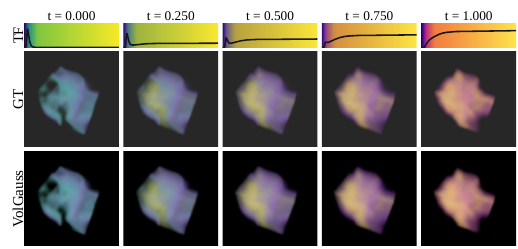}
  \caption{Continuous TF editing on held-out Turb c781 at a fixed camera. Columns interpolate from \texttt{tf00} to \texttt{tf20}; rows show the TF, reference, and VolGauss outputs from one checkpoint.}
  \label{fig:tf_sweep}
\end{figure}

\noindent\textbf{Transfer-function editing.} Figure~\ref{fig:tf_sweep} shows the same checkpoint following changes in color and opacity without per-TF optimization. Across the evaluated interpolation path, PSNR remains between 40.24 and 43.88 dB. The changing structures and consistently high reconstruction quality support TF editing with one feed-forward model along this path.

\subsection{Output-Budget Diagnostic}
\label{sec:budget_diagnostic}
We train independent 4k, 8k, 16k, and 32k models for 10,000 steps, using the same seed, shared non-query initialization, and 144 evaluation keys. Table~\ref{tab:budget_diagnostic_main} reports quality, generation latency, and storage at this common checkpoint.

The 8k model has the highest PSNR, whereas larger budgets improve LPIPS at increased generation and storage cost. Thus, increasing the prescribed count does not automatically improve all reconstruction metrics; output budget and training progress must be considered together.

At the same checkpoint, opacity $>0.01$ yields about 5,681 active Gaussians for 8k and 20,694 for 32k. Transparent slots still count toward the prescribed budget, whereas active primitive count is reported separately.

\subsection{Ablation Study}
\label{sec:ablation}
Table~\ref{tab:science_verified} examines the two FGRR operations under a matched warm-start protocol. All variants use 8,192 slots and the same training samples, learning-rate sequence, and 29,000 additional updates. The reported comparisons use one seed and the original six test volumes, yielding 144 reference--prediction comparisons. All variants inherit the same pretrained full-model initialization, so the intervention measures the contribution retained after matched fine-tuning.
\begin{table}[!t]
\centering
\small
\caption{Ablation of local reading and relational refinement.}
\label{tab:science_verified}
\setlength{\tabcolsep}{4pt}
\begin{tabular*}{\columnwidth}{@{\extracolsep{\fill}}lrrr@{}}
\toprule
Variant & PSNR$\uparrow$ & SSIM$\uparrow$ & LPIPS$\downarrow$ \\
\midrule
Full & \textbf{41.23} & \textbf{0.9772} & \textbf{0.1232} \\
No local read & \underline{40.87} & \underline{0.9758} & \underline{0.1264} \\
No relational refine. & \textit{40.60} & \textit{0.9751} & \textit{0.1311} \\
Neither & 40.26 & 0.9742 & 0.1328 \\
\bottomrule
\end{tabular*}
\end{table}

\noindent\textbf{Local field reading.} Removing local reading lowers PSNR from 41.23 to 40.87 dB and SSIM from 0.9772 to 0.9758. Reading the field at the predicted supports therefore improves reconstruction beyond the features already aggregated by the block queries.

\noindent\textbf{Relational refinement.} Removing neighbor interaction lowers PSNR to 40.60 dB and increases LPIPS from 0.1232 to 0.1311, the largest degradation among the individual removals. This supports refining each proposal with information from its neighbors to improve reconstruction quality.

\noindent\textbf{Joint removal.} Removing both operations lowers PSNR to 40.26 dB, below either individual removal. The larger loss under joint removal shows that retaining both operations is beneficial under the matched fine-tuning protocol.

\noindent\textbf{Interpretation.} The individual and joint removals expose complementary roles: direct field access sharpens support estimates, whereas relational refinement coordinates placements across block boundaries. Joint removal produces the largest degradation, consistent with a fixed-slot design in which each mechanism corrects a different source of error. The 10k study is separate from the ablation and shows how prescribed count trades quality against preparation cost. These distinctions also explain the measured trade-off: feed-forward generation removes preparation cost, while fitted references provide sharper detail. The appropriate criterion therefore depends on whether reuse and edit responsiveness matter more than per-pair reconstruction fidelity.

\FloatBarrier
\section{Conclusion}
VolGauss converts a scalar volume and TF into a prescribed Gaussian set using spatial queries, field-guided refinement, and explicit TF evaluation. Reusing the representation for camera navigation and regenerating it after TF edits supports interactive exploration, with a trade-off between output budget, fidelity, and preparation cost.

The experiments show a division between preparation and interaction. Direct volume input removes per-volume fitting and reference imagery from the preparation path, while a fixed query count keeps the number of Gaussian slots independent of voxel resolution. Fitted baselines still recover finer local structure, so VolGauss is best viewed as a compact feed-forward visualization pipeline rather than a replacement for high-capacity reconstruction.

The output-budget diagnostic further clarifies this role. More slots can improve a particular metric, but the study does not support treating a larger budget as uniformly better at the same training stage. The appropriate budget therefore depends on the target metric, storage, and interactive latency, rather than on voxel resolution alone.

The fixed budget also makes resource planning explicit: users can select a configuration according to the target metric, storage limit, and interactive latency. The same representation can then be reused across cameras, while a TF edit defines when regeneration is required. This separates a reusable scene representation from the appearance-dependent update.

\noindent\textbf{Limitations.} The study is limited to static regular fields, a fixed model per budget, and the evaluated TF family. Temporal and scattered data remain future work; a downstream interface could preserve the reusable representation while regenerating TF-dependent appearance. A practical next step is to cache generated Gaussians and update appearance only when the field is unchanged. Testing this caching policy across realistic camera and TF update schedules would complement the single-case timing study and show when reuse materially benefits interactive workflows.

\clearpage
\section*{LLM Usage Statement}
OpenAI Codex assisted with organizing the manuscript, editing language, checking correspondence between the description and the implementation, and preparing LaTeX sources. The authors are responsible for validating the method, experiments, citations, and final claims.

{\footnotesize\bibliographystyle{ieeenat_fullname}\bibliography{refs}}
\end{document}